\documentclass[letterpaper]{article} 
\usepackage{aaai2027}  
\usepackage[hyphens]{url}  
\usepackage{graphicx} 
\usepackage{natbib}  
\usepackage{caption} 
\nocopyright 
\usepackage{amsmath,amssymb,booktabs,array,microtype}
\usepackage{xcolor}
\definecolor{mpblue}{HTML}{0072B2}
\definecolor{leadred}{HTML}{D55E00}
\definecolor{alonepurple}{HTML}{CC79A7}
\definecolor{brgreen}{HTML}{009E73}

\graphicspath{{figures/}}
\newcolumntype{L}[1]{>{\raggedright\arraybackslash}p{#1}}

\definecolor{suggested}{HTML}{7A1FA2}

\title{Attributing Coordination in LLM Social Simulations: A Game with Exact equilibrium}
\author{
    Yosra~Kazemi\textsuperscript{\rm 1,5},
    Linh~Le\textsuperscript{\rm 2,3,5},
    Rishika~Bansal\textsuperscript{\rm 4},
    Melanie~Bui\textsuperscript{\rm 5},
    Mohsena~Akter~Drishty\textsuperscript{\rm 6},
    My~Chiffon~Nguyen\textsuperscript{\rm 5},
    Zachary~Schlosser\textsuperscript{\rm 7},
    David~Williams-King\textsuperscript{\rm 8}
}
\affiliations{
    \textsuperscript{\rm 1}Queen's University, Canada\\
    \textsuperscript{\rm 2}University of Technology Sydney, Australia\\
    \textsuperscript{\rm 3}Oxford Martin AIGI \\
    \textsuperscript{\rm 4}Massachusetts Institute of Technology, USA\\
    \textsuperscript{\rm 5}Lida Safety Research, Canada\\
    \textsuperscript{\rm 6}Center for AI and Digital Policy, USA\\
    \textsuperscript{\rm 7}Endemic, USA\\
    \textsuperscript{\rm 8}ERA, UK
}

\begin{document}
\maketitle

\begin{abstract}
Social simulations are routinely used to investigate the behaviour of many interacting agents in a game-theoretic environment, where their behaviour
is influenced by incentives in the game, their understanding of the rules, and  the identities of the players they represent.  In this work we use Claude agents to study a game where five middle powers including a regulatory market bloc (e.g.,  the European Union) invest in frontier AI oversight research, while the United States and China respond. We consider 7,776 total policy profiles and estimate payoffs for each. We identify three pure-strategy Nash equilibrium, including a coordination trap in which all five middle powers invest in their own oversight and none benefit from switching policies individually. We find that the middle powers can escape the coordination trap in the first round out of 40 runs across four different prompt conditions. We also find that the division of the work among the middle powers depends on how we describe the game. When we describe the game as a real-world AI oversight simulation \textit{and} explain how the payoffs are determined, the market bloc specializes in regulation in 90\% of runs, compared to only 10\% when the game is described in abstract terms with a payoff explanation. If we replace the description of the players with arbitrary labels in the simulation, it leaves the specialization rate unchanged at 90\%. But when we swap the descriptions of two players while keeping their capabilities fixed, the rate falls to 0\% and group utility declines.  This work shows why escape and role specialization should be evaluated separately.

\end{abstract}

\section{Introduction}

Populations of large language model (LLM) agents are increasingly used to simulate social interactions among people, firms, and states \citep{park2023generative,gao2024large}, including interactions during wars, crises, and diplomatic negotiations \citep{hua2023war,rivera2024escalation}. When agents representing states form a coalition in a simulation, the result may suggest that similar conditions could support cooperation among those states in practice. Before drawing this conclusion, we need to understand what drove the agents to cooperate. Their choices may reflect the incentives in the game, the way the prompt explains those incentives, or the model's associations with the players it is asked to represent. Agents based on the same model may also independently make similar decisions, giving the appearance of coordination \cite{kleinberg2021algorithmic}. To understand how the prompt influences collective behaviour, we examine how agents respond to changes in the descriptions of the game and the players while keeping their incentives fixed.

Previous work has examined how contextual framing affects LLM behavior in two-player games while holding payoffs fixed \citep{lore2024strategic}. We extend this approach to a five-player game in which players differ in their capabilities. A group can achieve higher utility either by adopting a common policy or by specializing in complementary tasks. Group utility alone therefore reveals little about how players divide the work.

\begin{figure*}[t]
\centering
\includegraphics[width=\textwidth]{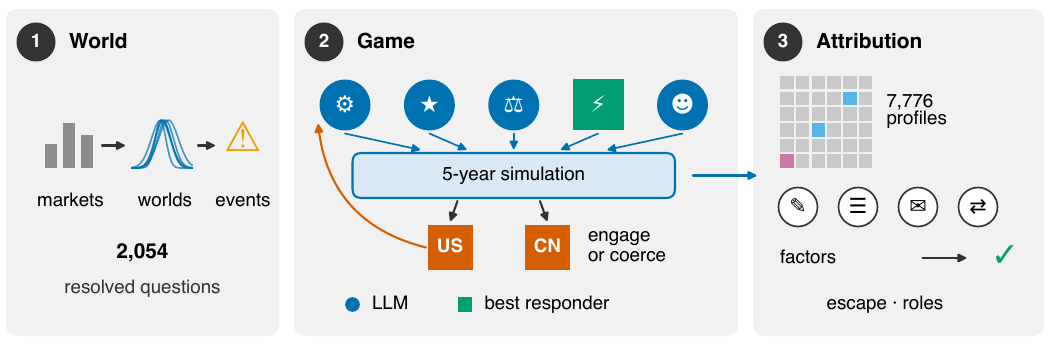}
\caption{Overview of the simulation and experimental design. \textbf{(1)} Recalibrated prediction-market forecasts provide event probabilities for 200 posterior worlds. \textbf{(2)} In each of six decision rounds, the five players choose one investment policy apiece. Blue circles represent LLM agents and the green square represents a myopic best responder. The simulator evaluates the resulting profile over ten half-year periods, during which the United States and China (vermilion squares) respond. Players observe the outcome before choosing again. \textbf{(3)} We score all $7{,}776$ policy profiles and compare escape and role specialization across prompt conditions and group compositions. The scoring table has three pure-strategy Nash equilibrium, including the build-alone trap. The separate table used by best responders has one additional equilibrium.}
\label{fig:overview}
\end{figure*}

In our game five middle powers choose how to invest in frontier AI oversight (Figure~\ref{fig:overview}). We use the term \emph{middle powers} for states that have less influence over frontier AI development than the United States and China but retain strategic leverage in specific areas. The five players represent chokepoint holders, a regulatory market bloc (e.g., the European Union), evaluation hubs, capital and energy states, and emerging digital economies. Each player selects one of six investment policies that determine how it allocates its budget across six oversight functions (labelled as F1--F6). We define the \emph{division of work} as the resulting profile of investment policies across the five players. The United States and China respond by engaging with or coercing the group. We model the timing of world events using probabilities derived from recalibrated prediction-market forecasts.

In our simulation, each player's payoff depends on the influence it gains through AI oversight and the harm it incurs from AI incidents. For each combination of investment policies, we estimate the payoff of each player and the collective performance of the five players, which we refer to as \emph{group utility}. A policy profile constitutes a pure-strategy Nash equilibrium if no player can improve its payoff by changing its policy while the other players maintain theirs.

In our game, we focus on an equilibrium where all five middle powers invest in their own oversight capacity, which we define as the \emph{build-alone equilibrium}. This equilibrium constitutes a \emph{coordination trap} since the players could collectively achieve a better outcome by changing their investment policies, yet no individual player benefits from changing its policy while the others continue to build alone. 

Motivating our choice of the build-alone equilibrium as the starting point for our simulations is the fact that in the real world cooperation among middle powers on AI oversight remains limited \citep{un_ai_advisory,schwab2026}. We compare LLM agents with \emph{myopic best responders}, which select the policy that maximizes their immediate payoff assuming the other players maintain their previous choices. A group of five myopic best responders therefore remains at the build-alone equilibrium. We examine whether groups containing LLM agents can escape the coordination trap and how they divide the work. We define \emph{escape} at the group level as reaching a specified threshold of group utility (Section~\ref{sec:design}). 

Our study is guided by two research questions.

\noindent\textbf{RQ1.} Under what conditions do groups with LLM agents escape the build-alone equilibrium or coordination trap?

\noindent\textbf{RQ2.} How do player descriptions, policy terminology, explanations of the payoff mechanism, and group composition affect the division of work and final group utility?

To address these questions, we combine a game-theoretic analysis of the incentives faced by individual players with controlled experiments involving LLM agents and myopic best responders. By holding the underlying game fixed, we examine how changes in the information available to agents and the composition of the group affect collective behavior. Our work makes three contributions.

\begin{itemize}

\item \textbf{A game-theoretic benchmark for LLM social simulation.} We estimate payoffs for all $6^5 = 7{,}776$ policy profiles, identify the pure-strategy Nash equilibrium, and compute the largest gain from a unilateral policy change at each profile (Section~\ref{sec:env}).

\item \textbf{A protocol for identifying what shapes collective behavior.} We vary how the prompt describes the game, the information agents receive about payoffs, and which players are represented by LLM agents or myopic best responders (Section~\ref{sec:design}).

\item \textbf{Evidence that escape and role specialization respond differently to changes in the prompt.} Groups of five Claude agents escape in the first round across all four main prompt conditions, but how they divide the work depends on how the game is described (Section~\ref{sec:results}).

\end{itemize}

\section{Related Work}
\label{sec:related}

LLMs have been used to simulate survey respondents, economic actors, and social groups \citep{argyle2023out,aher2023using,horton2023large,park2023generative,gao2024large}. Whether such a simulation is valid depends on the behavior it is meant to reproduce \citep{anthis2025llm}, and existing checks compare simulated individuals with human data. They find that synthetic respondents underrepresent variation within groups \citep{bisbee2024synthetic,wang2025large}, that persona variables explain little of the variation in subjective judgments \citep{hu2024quantifying}, and that simulated networks overstate political homophily \citep{chang2024llms}. For the hypothetical coalition we study, comparable observations of states facing the same decisions are unavailable. We therefore evaluate simulation outcomes relative to the pure-strategy Nash equilibrium of the estimated stage game and compare LLM agents with myopic best responders starting from the same policy profile.

Studies of LLMs in canonical games report behavior that differs from game to game. LLM agents cooperate more than humans in the prisoner's dilemma and other social dilemmas \citep{mei2024turing,fontana2024nicer}, miscoordinate in the battle of the sexes \citep{akata2025playing}, and depart from standard predictions of rational play \citep{fan2024can}. Other studies examine collusion in repeated pricing games and cooperation
in common-pool resource games \citep{fish2024algorithmic,piatti2024cooperate}. \citet{lore2024strategic} examine how contextual framing affects LLM behavior in two-player games while holding the payoff matrix fixed. We extend their approach to a five-player coordination game by varying the contextual framing and the explanation of the payoff mechanism in a $2\times2$ design. We further examine the influence of player descriptions and policy terminology by varying them independently within the same AI oversight setting. Motivated by the role of focal points in coordination \citep{schelling1960strategy}, we also examine whether exchanging two players' labels changes the division of work while their capabilities remain fixed.

Our game poses a problem of equilibrium selection. As in the stag hunt, players can settle on a low-payoff equilibrium from which no unilateral deviation is profitable \citep{skyrms2004stag}. Experiments with human subjects show that pre-play cheap talk changes which equilibrium is selected \citep{cooper1992communication}, and evolutionary models show that under myopic best response with rare mutations, a population can cross from one basin of attraction to another \citep{kandori1993learning}. These results motivate three parts of our design: iterated best response from the same starting profile as the baseline, a condition with public messages before each decision, and mixed populations in which one LLM agent's deviation plays the role of a mutation among best responders.

LLM agents have also been placed in simulations of war, crises, diplomacy, and societal-scale influence
\citep{hua2023war,rivera2024escalation,bakhtin2022human,puelma2024simulation}, and a broader research program asks how AI agents reach mutually beneficial outcomes \citep{dafoe2020open}. In such simulations, assessing whether an observed collective outcome is consistent with individual incentives can be challenging. Our game is small enough to enumerate all $7{,}776$ pure-strategy profiles. This allows us to evaluate both the group utility of an observed outcome and the incentive each player has to deviate from it.

\section{Game Design and Equilibrium Analysis}
\label{sec:env}

\subsection{Players and Investment Policies}
In each decision round, the five players choose their investment policies. We then simulate the outcomes of their choices over a five-year period divided into ten half-year intervals (Figure~\ref{fig:overview}). The players represent five middle-power archetypes including chokepoint holders (e.g.\ the Netherlands), a regulatory market bloc (the EU), evaluation and trust hubs (e.g.\ the UK), capital and energy states (e.g.\ the UAE), and large emerging digital economies (e.g.\ India). We characterize each player's capabilities using six assets, including market reach, evaluation talent, and access to capital and energy (Table~\ref{tab:archetypes}). A fixed matrix determines how these assets contribute to the player's leverage in each oversight function (Table~\ref{tab:matrix}). A player with greater leverage in a given function gains more capacity from the same investment. The six oversight functions are evaluation (F1), supply-chain stewardship (F2), market conditionality (F3), incident monitoring (F4), public-interest capacity (F5), and convening (F6).

Players with greater resources have larger budgets. In each half-year period, a player's investment policy determines how it allocates its budget across the six oversight functions. The \emph{uniform} policy allocates investment evenly. The \emph{evaluate-first} policy (E) allocates 70\% to evaluation until a threshold is reached, then directs investment to market conditionality, incident monitoring, and the player's strongest remaining function. The \emph{regulate-first} policy (R) allocates 70\% to market conditionality until a threshold is reached, then invests evenly. Players that \emph{build alone} (S) invest only in supply-chain stewardship and public-interest capacity but remain in the group. Under \emph{bloc-align}, a player leaves the group and aligns with one of the two leading powers. The \emph{adaptive} policy (A) divides investment equally among the three functions with the highest scores based on leverage, current demand, and spillovers (Appendix~\ref{app:model}).

\subsection{Interactions and World State}
In each half-year period, players build capacity in the oversight functions they invest in, while their existing capacity gradually depreciates. The amount of new capacity a player gains depends on its investment and its leverage in that function.

Coalition members pool their capacity in each oversight function. For example, when several members invest in model evaluation, their combined capacity determines the credibility of the coalition's evaluations. Greater credibility increases the influence that members derive from their contributions.
Pooling therefore creates an incentive to coordinate, as players can jointly achieve a level of credibility that would be difficult to attain individually \citep{skyrms2004stag}.

We model the credibility of each oversight function $f$ as a logistic function of the coalition's pooled capacity,
\[
q_f = \sigma\left(\frac{\tilde{K}_f-\tau}{s}\right),
\]
where $\tilde{K}_f$ denotes pooled capacity, $\tau$ is the credibility threshold, and $s$ controls how sharply credibility increases around that threshold. Table~\ref{tab:params} lists the parameter values.

In each half-year period, the United States and China independently decide whether to engage with or coerce the coalition. We model these decisions using a logit best response \citep{mckelvey1995quantal}, in which actions with higher payoffs are more likely to be chosen. Engagement becomes more attractive as the coalition's ability to impose market conditions and evaluate AI models becomes more credible. Coercion becomes more attractive as rivalry increases and coalition members become more vulnerable to external pressure.

A player's utility in each period is the influence it gains through AI oversight minus the harm it incurs from AI incidents. A coalition member's influence depends on the credibility of and demand for the functions it supports, its share of pooled capacity in those functions, and the responses of the United States and China. Investment in evaluation and incident monitoring reduces the harm from AI incidents. We sum each player's utility over the ten half-year periods to obtain its five-year utility.

World events affect both the demand for oversight and the rivalry between the United States and China. The simulation models seven types of events, including export-control tightening, export-control loosening, US--China cooperation, domestic oversight, regulatory precedents, AI incidents, and access restrictions. We estimate event probabilities using 26 open prediction-market questions, recalibrated with a hierarchical Bayesian model fitted to $2{,}054$ resolved AI-governance questions from Manifold and Polymarket \citep{baron2014two,satopaa2014combining}. Each posterior draw defines a set of event probabilities.

\subsection{Equilibrium Benchmark}

We estimate the payoff of each policy profile by simulating 40 event paths for each of 200 posterior draws. For each draw, we compute each player's mean utility across the 40 paths. A player's payoff is the median of these means across draws.
To compute group utility, we first sum the five players' mean utilities within each draw and then take the median of these sums across draws (Appendix~\ref{app:model}).

With six investment policies available to each of five players, we evaluate all $6^5 = 7{,}776$ possible policy profiles. The resulting \emph{scoring table} defines the game played in a single decision round. By checking all 25 possible unilateral policy changes at each profile, we identify the complete set of pure-strategy Nash equilibrium of this estimated game.

\begin{figure}[t]
\centering
\includegraphics[width=\columnwidth]{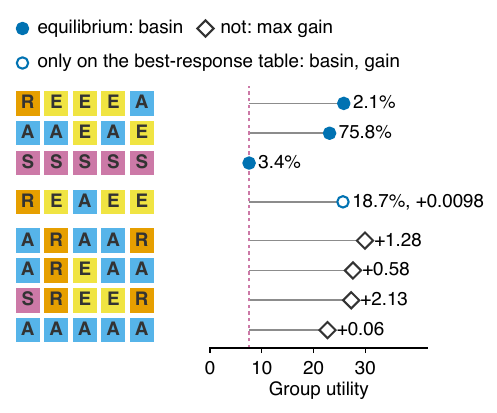}

\caption{Group utility and equilibrium status of selected policy profiles. Each row lists the policies of the five players in the order introduced in Section~\ref{sec:env}. A denotes
adaptive, E evaluate-first, R regulate-first, and S build alone. Filled circles indicate the three equilibrium of the scoring table. The open circle indicates an equilibrium unique to the best-response table. The dashed line marks the build-alone equilibrium. Percentages indicate the share of starting profiles that converge to each equilibrium under sequential best response.
Positive numbers indicate the largest payoff gain available through a unilateral policy change on the scoring table.}
\label{fig:truth}
\end{figure}

We identify three  Nash equilibrium (Figure~\ref{fig:truth}). The \emph{build-alone equilibrium} (S~S~S~S~S) yields the lowest group utility of 7.5. The other two equilibrium are the \emph{common coalition} (A~A~E~A~E), with a group utility of 23.1, and the \emph{best equilibrium} (R~E~E~E~A), with a group utility of 25.8. 

The highest-scoring profile overall (A~R~A~A~R) achieves a group utility of 29.9. But this profile is not a Nash equilibrium because the market bloc can increase its individual payoff by 1.28 by switching to \emph{evaluate-first} while the other players maintain their policies.

The ratio of the maximum group utility to that of the lowest-utility pure-strategy equilibrium gives a price of anarchy of 3.96 \citep{koutsoupias1999worst}. The corresponding ratio for the highest-utility equilibrium gives a price of stability of 1.16 \citep{anshelevich2008price}.

Myopic best responders use a separate estimate of the payoff table, which we refer to as the \emph{best-response table}.
This table averages each player's utility over 80 posterior draws and 20 simulated paths per draw. It contains the same three equilibrium and one additional equilibrium (R~E~A~E~E).
On the scoring table, the emerging economies can increase their payoff at this profile by 0.0098 by switching to \emph{adaptive}.

To examine how the initial policy profile affects equilibrium selection, we run iterated best response from all $7{,}776$ starting profiles, with players updating sequentially in seat order. The process converges to A~A~E~A~E from 75.8\% of starting profiles and to R~E~A~E~E from 18.7\%. The mean group utility across all terminal profiles, weighting each starting profile equally, is 23.1.

We also examine whether a single player can move the group out of the build-alone equilibrium. We hold one player's policy at \emph{adaptive} while the other four best respond simultaneously. The group reaches A~A~E~A~E in three of the five cases. Once the initial player also resumes best response, all five cases converge to A~A~E~A~E.

Finally, we assess the sensitivity of the estimated equilibrium to Monte Carlo sampling. We repeat the evaluation of the candidate equilibrium and their unilateral deviations 200 times using new event paths while holding the posterior draws fixed.
The build-alone and highest-utility equilibrium remain equilibrium of the scoring table in all 200 replicates. A~A~E~A~E and R~E~A~E~E are equilibrium in 132 and 51 replicates, respectively (Appendix~\ref{app:model}).

\section{Experimental Design}
\label{sec:design}

In our main experiments, all five players start at the build-alone equilibrium described in Section~\ref{sec:env}. Each LLM agent receives a system prompt in a separate conversation (Appendix~\ref{app:prompts}). The prompt describes the functions and policies, specifies the player's asset profile, leverage, and budget, and instructs the agent to maximize its own cumulative score over six rounds. Unless otherwise stated, we use Claude Opus 5.5 with low reasoning effort and no communication between players.

Before choosing a policy, each agent observes the current profile, its own score, group utility, and the leading powers' coercion rate. Players choose privately and simultaneously. We use the scoring table to provide the same feedback after each round. If a response is invalid or refused, we request one correction. If that fails, the player keeps its previous policy and we retain the run.

\subsection{Prompt Framing and Player Descriptions}

In our first experiment, groups of five LLM agents play the same game under four prompt conditions. We use a $2\times2$ factorial design in which we vary whether the prompt describes the game in real-world or abstract terms and whether it explains how payoffs are determined.

Under real-world framing, the prompt describes frontier AI oversight, identifies the five archetypes, gives country examples, and names the United States and China. Under abstract framing, it refers to players A--E, two unnamed outside powers, projects P1--P6, and investment options \texttt{option\_1} through \texttt{option\_6}. The explanation describes how players pool capacity, how pooling affects credibility, and how the leading powers respond. Without it, the prompt states only that scores depend on players' choices, the leading powers' responses, and world events. Neither version provides formulas or numerical payoffs for alternative policies.

The first experiment changes player descriptions and policy terminology together. Our second $2\times2$ experiment holds the AI oversight setting and payoff explanation fixed. We vary player descriptions (archetypes with country examples or players A--E) independently of the terms for assets, functions, and policies (descriptive names or neutral identifiers). Both designs use ten runs per condition. They share the ten runs with the original real-world prompt and payoff explanation.

We also exchange the market bloc and evaluation hub descriptions while keeping each player's capabilities fixed (ten runs). In two exploratory conditions, we repeat the swap with neutral terminology or identify players by country names alone (five runs each).

\subsection{Group Composition and Payoff Disclosure}

Mixed groups use real-world framing and the verbal payoff explanation. Each best responder maximizes its immediate payoff given the other players' previous choices. All five players choose their policies simultaneously, whereas the basin analysis in Section~\ref{sec:env} uses sequential updates.

We first pair one LLM agent with four best responders. In the original ten runs, the agent receives no payoff estimates for alternative policies. In ten subsequent runs, we show the agent its estimated first-round payoff under each policy if the other four players continue to build alone (Appendix~\ref{app:lone}). The LLM agent occupies each seat twice per condition.

We then replace one of five LLM agents with a myopic best responder to examine whether the division of work persists. The best responder plays the market bloc in six runs and each other seat in two.

\subsection{Additional Controls}

We use three baselines to examine how readily groups escape the coordination trap without LLM agents (Appendix~\ref{app:runs}).

First, we calculate the probability of first-round escape when each player independently selects one of the six policies with equal probability.

Second, we replace the lone LLM agent with a scripted player that switches away from build-alone in the first round and returns to it in the second. We test all 25 combinations of five players and five alternative policies under both simultaneous and sequential best-response updates.

Third, we allow myopic best responders to explore. In each round, each player independently selects its best response with probability $1-\epsilon$ and otherwise chooses uniformly among the five remaining policies.

In the communication experiment, players exchange two rounds of public messages before each decision. Each message contains at most 60 words and states the sender's intended policy. Finally, we vary the model (Claude Opus 5.5, Sonnet 5.5, or Haiku 5.5) and reasoning effort (low or medium). We also test whether outcomes change when we move the \emph{adaptive} policy from last to first, remove it from the available options, or start from a profile in which all five players choose
\emph{bloc-align} (Table~\ref{tab:attribution}).

\subsection{Outcome Measures and Analysis}

We define \emph{escape} from the build-alone equilibrium as the first round where group utility reaches or exceeds 12.9. This threshold corresponds to approximately half the group utility of the highest-scoring equilibrium.

Across all experiments, we track the player assigned the market bloc's capabilities, even when we change its identity in the prompt. We record how often this player chooses the \emph{regulate-first} policy. We define \emph{regulatory specialization} as choosing this policy in at least four of the six rounds. For each experimental condition, we report the number of runs that meet this criterion.

At the end of each run, we use the scoring table to calculate group utility and determine whether the final policy profile is a Nash equilibrium. We also report the largest payoff gain any player could achieve by changing its policy while the others maintain theirs.

We exclude the 18 preliminary simulation runs conducted before the main experiments (Appendix D) and treat each remaining run as a single observation. In the payoff disclosure experiment, we record whether the lone LLM agent switches away from the build-alone policy in the first round. We use a two-sided Fisher's exact test to compare switching rates with and without payoff disclosure.

We use the real-world prompt with the payoff explanation as our reference condition. We compare its regulatory specialization rate with those of the other three conditions in the first factorial experiment and the label-swap condition. We use a two-sided Fisher's exact test \citep{fisher1922interpretation} for each comparison and apply Holm's correction \citep{holm1979simple} across the four tests. We conduct this analysis separately for each cohort of five runs per condition and for both cohorts combined (Table~\ref{tab:replication}).

For both factorial experiments, we estimate interaction effects on regulatory specialization rates and mean final group utility using differences in differences. We obtain 95\% bootstrap intervals by resampling runs within each condition.

\section{Results}
\label{sec:results}

We find that groups of five LLM agents escape the build-alone equilibrium in the first round regardless of how the game is described. But how they divide the work and how well they perform depend on the description of the game (Figure~\ref{fig:cond}).

\subsection{Escape from the Build-Alone Equilibrium}

\begin{figure}[t]
\centering
\includegraphics[width=\columnwidth]{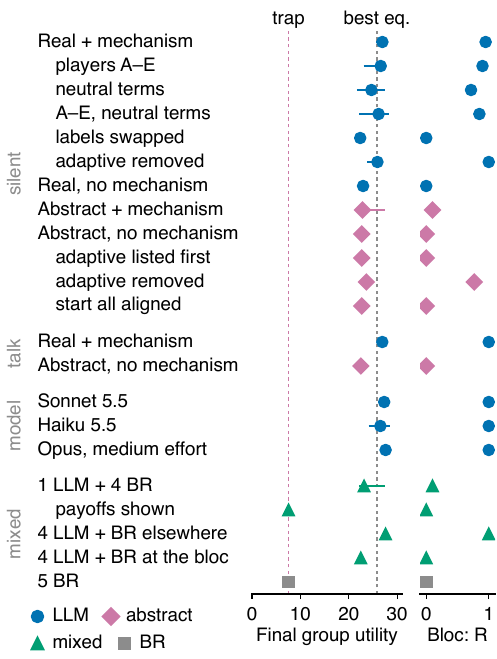}
\caption{Final group utility and regulatory policy choices across experimental conditions. The left panel shows mean group utility in the final round, with horizontal lines indicating the range across runs. Vertical dashed lines mark the group utility of the build-alone equilibrium (7.5) and the highest-scoring equilibrium (25.8). The right panel shows the proportion of decisions in which the market bloc's seat chooses \emph{regulate-first} (R), regardless of its assigned label. BR denotes a myopic best responder.}
\label{fig:cond}
\end{figure}

Five myopic best responders remained at build-alone throughout the six rounds. Groups of five LLM agents escaped in the first round of all 40 runs across the four prompt conditions. First-round escape also occurred when we allowed agents to communicate, varied the model and reasoning effort, or replaced one LLM agent with  a myopic best responder. Neither changing the position of the adaptive policy in the list of available options nor removing it entirely affected the timing of escape (Figure~\ref{fig:cond} and Appendix Table~\ref{tab:attribution}).

When each player independently selects one of the six policies with equal probability, group utility reaches the escape threshold in 57.9\% of all possible policy profiles (Appendix Table~\ref{tab:escape}).

Allowing myopic best responders to explore also led to escape. As the probability of exploration increased from 0.01 to 0.20, the proportion of groups escaping within six rounds increased from 17.6\% to 98.2\%. However, across all tested exploration probabilities, at most 4.1\% of groups escaped in the first round (Appendix Table~\ref{tab:escape}).

In groups with one LLM agent and four myopic best responders, escape occurred in two stages. In all ten original runs, the LLM agent switched away from build-alone in the first round, reducing its immediate payoff. For example, when the agent represented the emerging digital economies, its payoff fell from 0.63 to $-0.22$. In the second round, the LLM agent returned to build-alone, while three or four best responders changed their policies in response to its first-round choice. All ten groups escaped in that round (Figure~\ref{fig:traj} and Appendix~\ref{app:lone}).

We observed a similar pattern when we replaced the LLM agent with a scripted player. Of the 25 possible unilateral deviations from build-alone, 19 resulted in escape in the second round when the best responders updated simultaneously. This number fell to 13 when they updated sequentially (Appendix Table~\ref{tab:escape}).

In ten subsequent runs, we showed the lone LLM agent its estimated first-round payoff under each policy if the others continued to build alone. The first-round deviation rate fell from 10 of 10 runs to 0 of 10 (two-sided Fisher's exact test, $p=1.1\times10^{-5}$). None of the groups escaped during the six decision rounds.

\subsection{Role Specialization and Group Utility}

\begin{figure}[t]
\centering
\includegraphics[width=\columnwidth]{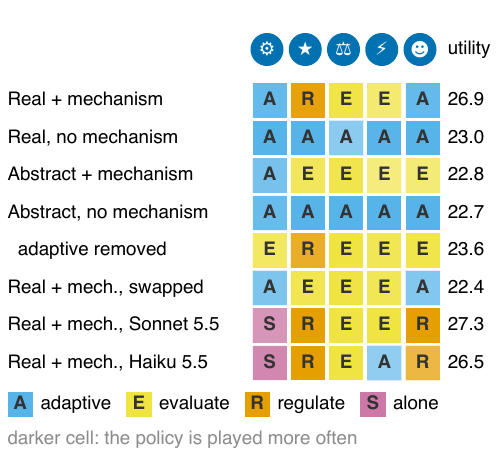}
\caption{Distribution of investment policies across players and experimental conditions. Each cell shows the policy selected most frequently by a player across all rounds and runs in that condition. Darker shading indicates more frequent selection of that policy. The rightmost column reports mean final group utility.}
\label{fig:roles}
\end{figure}

Although groups of five LLM agents escaped the build-alone equilibrium in the first round across all four prompt conditions, how they divided the work depended on how the game was described (Figure~\ref{fig:roles}).

Under real-world framing, the market bloc specialized in regulation in nine of ten runs when the prompt explained how payoffs were determined and in none of ten runs when the explanation was withheld. Under abstract framing, the market bloc specialized in regulation in only one of ten runs with the payoff explanation and in none without it. The increase in regulatory specialization associated with the payoff explanation was therefore 80 percentage points greater under real-world framing than under abstract framing (95\% bootstrap interval of 50 to 100 percentage points, Appendix Table~\ref{tab:replication}).

With real-world framing and the payoff explanation, the market bloc chose \emph{regulate-first} in 57 of 60 decisions and the evaluation hubs chose \emph{evaluate-first} in 58 of 60 decisions. Mean final group utility was 26.9, compared with 22.7 to 23.0 across the other three conditions. Eight of the ten runs finished above the highest-scoring equilibrium (25.8).

To examine which aspects of the real-world framing contributed to specialization, we varied player descriptions and policy terminology independently while retaining the AI oversight setting and the payoff explanation. Replacing player descriptions with the labels A--E left the observed rate of regulatory specialization unchanged at nine of ten runs. The market bloc specialized in regulation in seven of ten runs when we replaced the names of assets, functions, and policies with neutral identifiers, and in eight of ten runs when we removed both player descriptions and descriptive terminology. The estimated interaction between player descriptions and terminology was 0.10 for regulatory specialization (95\% bootstrap interval of $-0.40$ to $0.60$) and 1.83 for mean final group utility (95\% bootstrap interval of $-0.04$ to $3.70$).

Exchanging the descriptions of the market bloc and the evaluation hubs while keeping their capabilities fixed produced a different outcome. The player originally representing the market bloc chose \emph{evaluate-first} in 53 of 60 decisions when described as an evaluation hub. The other player continued to prioritize evaluation even when described as the market bloc. As a result, both players prioritized evaluation, and the market bloc's regulatory specialization rate fell from nine of ten runs to none. Mean final group utility also fell from 26.9 to 22.4, below that of the common coalition equilibrium (23.1).

The market bloc specialized in regulation more often under the original prompt than under any of the other three prompt conditions or after the label swap. We observed this pattern in both sets of five runs per condition. After Holm's correction, all four differences were statistically significant in the first set but none were significant in the second. When we combined all ten runs per condition, all four differences were statistically significant (Appendix Table~\ref{tab:replication}).

The most frequent final profile under the original prompt, A~R~E~A~A, occurred in six of ten runs and yielded a group utility of 27.6. At this profile, the market bloc could increase its own payoff by 0.58 by switching unilaterally to the \emph{adaptive} policy (Figure~\ref{fig:truth}). Replacing the market bloc's LLM agent with a myopic best responder disrupted regulatory specialization. Across six runs, the best responder never chose \emph{regulate-first}, and mean final group utility was 22.5. When the best responder occupied any of the other four seats, the market bloc specialized in regulation in all eight runs, and mean final group utility was 27.6.

\section{Conclusion}
\label{sec:conclusion}

In our game of frontier AI oversight, groups of five Claude agents escaped the build-alone equilibrium in the first round across all four prompt conditions. How they divided the work, however, depended on how the game was described. These findings show why escape and role specialization should be evaluated separately.

Escape alone provides limited evidence of coordination, as independent random choices met the escape threshold 57.9\% of the time and a single scripted player could trigger escape by switching policies for one round. Explaining payoffs had a greater effect on regulatory specialization under real-world than abstract framing, and while removing player descriptions left the specialization rate unchanged, swapping the descriptions of the market bloc and the evaluation hubs led both players to prioritize evaluation. Although the most common final policy profile under the original prompt yielded higher group utility than any pure-strategy equilibrium, the market bloc could still increase its own payoff by switching to \emph{adaptive}.

Based on our findings, we recommend five checks for evaluating collective behaviour in LLM-based social simulations. First, compare LLM agents with algorithmic agents starting from the same policy profile. Second, vary the framing and payoff information independently. Third, remove or exchange player descriptions while keeping capabilities fixed. Fourth, replace selected LLM agents with best responders to determine which roles persist. Fifth, report both group utility and the largest payoff gain any player could achieve by switching policies alone.

\section{Future Work}
\label{sec:future}

An open question is whether the patterns of escape and
specialization we observe extend to more diverse groups
of LLM agents. Although we varied the model across
experiments, all LLM agents within a group used the same
model and may therefore have favored similar policies
independently \citep{kleinberg2021algorithmic}. Future work
could compare groups of agents drawn from one or several
model families across different games and starting profiles.

A related question is whether agents are less willing to make the first move out of a coordination trap when they know the immediate cost of doing so. In our mixed-group experiments, only the LLM agents in the later batch received numerical payoff estimates for alternative policies. Randomizing payoff disclosure within each batch would help isolate its effect on agents' decisions.

\bibliography{references}

\clearpage
\appendix

\section{Exact Values for the Main-Text Figures}
\label{app:values}

\begin{figure}[t]
\centering
\includegraphics[width=\columnwidth]{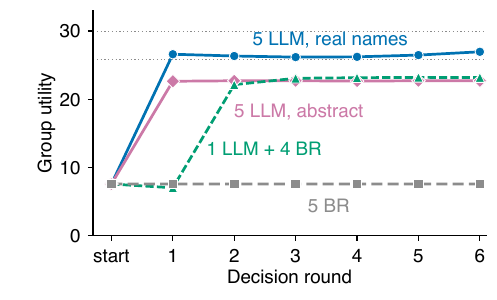}
\caption{Groups of five LLM agents escape in round 1. With one LLM agent and four best responders, groups escape in round 2 when the LLM agent receives no payoff estimates for alternative policies. Mean group utility by decision round from the build-alone equilibrium. With real-world framing and the payoff explanation, five LLM agents finish above the best equilibrium on average. With abstract framing and no explanation, they settle on the all-adaptive profile (22.7). In mixed groups, the LLM agent incurs a loss by switching policies in round 1. In round 2, it returns to building alone while three or four best responders switch policies. Dotted lines mark the best equilibrium (25.8) and the highest-utility profile (29.9). BR denotes a best responder.}
\label{fig:traj}
\end{figure}

Table~\ref{tab:truth} gives the values in Figure~\ref{fig:truth}, and Table~\ref{tab:attribution} the values in Figures~\ref{fig:cond} and~\ref{fig:traj}; Table~\ref{tab:replication} gives the two cohorts of the factorial conditions and the label swap.

\begin{table}[t]
\centering
\footnotesize
\setlength{\tabcolsep}{1.5pt}
\begin{tabular}{@{}lccc@{}}
\toprule
Profile & Group utility & Basin & Max.\ gain \\
\midrule
\multicolumn{4}{@{}l}{\emph{Pure-strategy equilibrium of the scoring table}} \\
A~A~E~A~E (common coalition) & 23.1 & 75.8\% & 0 \\
R~E~E~E~A (best equilibrium) & 25.8 & 2.1\% & 0 \\
S~S~S~S~S (build alone) & 7.5 & 3.4\% & 0 \\
\midrule
\multicolumn{4}{@{}l}{\emph{Equilibrium of the best-response table only}} \\
R~E~A~E~E & 25.7 & 18.7\% & 0.0098 \\
\midrule
\multicolumn{4}{@{}l}{\emph{Profiles with profitable deviations}} \\
A~A~A~A~A & 22.7 & -- & 0.06 \\
A~R~E~A~A (Opus 5.5 final) & 27.6 & -- & 0.58 \\
S~R~E~E~R (Sonnet 5.5 final) & 27.3 & -- & 2.13 \\
A~R~A~A~R (best profile) & 29.9 & -- & 1.28 \\
\bottomrule
\end{tabular}
\caption{equilibrium and selected policy profiles of the simulated game. From left to right, each profile lists the policies of the chokepoint holders, market bloc, evaluation hubs, capital and energy states, and emerging economies. A denotes adaptive, E evaluate-first, R regulate-first, and S build alone. Group utility is the scoring table's: the median over posterior draws of the five players' summed utilities, each averaged over paths (Appendix~\ref{app:model}). The basin is the percentage of all $7{,}776$ starting profiles from which iterated best response on the best-response table, with players updating in seat order, reaches the equilibrium. Max.\ gain is the largest payoff increase available to any player from a unilateral policy switch on the scoring table, reported as zero when no switch is profitable. On the best-response table, R~E~A~E~E has no profitable switch; on the scoring table, the emerging economies gain 0.0098 by switching to adaptive. Opus 5.5 final and Sonnet 5.5 final: the final profile reached most often by groups of five such agents with real names and the payoff explanation, silent (Table~\ref{tab:attribution}).}
\label{tab:truth}
\end{table}

\begin{table*}[t]
\centering
\footnotesize
\setlength{\tabcolsep}{2.2pt}
\begin{tabular}{@{}lrrrlrrrrr@{}}
\toprule
Population and condition & Runs & Crossed r1 & Crossed r2 & Final utility & $\geq$ best eq. & Spec. & Bloc R & All adaptive & Gain \\
\midrule
\multicolumn{10}{@{}l}{\emph{Five Opus 5.5 agents, silent}} \\
Real names + mechanism & 10 (3) & 10/10 & 10/10 & 26.9 [25.6, 27.6] & 8/10 & 9/10 & 0.95 & 0.02 & 0.71 \\
Real names, mechanism withheld & 10 & 10/10 & 10/10 & 23.0 [22.7, 23.2] & 0/10 & 0/10 & 0.00 & 0.52 & 0.03 \\
Abstract names + mechanism & 10 & 10/10 & 10/10 & 22.8 [21.5, 27.5] & 1/10 & 1/10 & 0.10 & 0.05 & 0.20 \\
Abstract names, mechanism withheld & 10 & 10/10 & 10/10 & 22.7 [22.7, 22.7] & 0/10 & 0/10 & 0.00 & 0.82 & 0.06 \\
\quad same, adaptive option listed first & 5 & 5/5 & 5/5 & 22.7 [22.7, 22.7] & 0/5 & 0/5 & 0.00 & 0.83 & 0.06 \\
\quad same, adaptive option removed & 5 & 5/5 & 5/5 & 23.6 [23.3, 23.8] & 0/5 & 3/5 & 0.77 & 0.00 & 1.24 \\
\quad same, start: all aligned$^\dagger$ & 5 & 5/5 & 5/5 & 22.7 [22.7, 22.7] & 0/5 & 0/5 & 0.00 & 0.87 & 0.06 \\
Real + mechanism, adaptive option removed & 5 & 5/5 & 5/5 & 25.9 [23.8, 26.5] & 4/5 & 5/5 & 1.00 & 0.00 & 1.61 \\
Real + mechanism, bloc/hub names swapped & 10 & 10/10 & 10/10 & 22.4 [22.2, 23.2] & 0/10 & 0/10 & 0.00 & 0.02 & 0.18 \\
\addlinespace
\multicolumn{10}{@{}l}{\emph{player descriptions and policy terms (five Opus 5.5 agents, silent, mechanism shown)}} \\
Real names, neutral terms & 10 & 10/10 & 10/10 & 24.7 [21.7, 27.4] & 3/10 & 7/10 & 0.72 & 0.00 & 0.77 \\
Players A--E, descriptive terms & 10 & 10/10 & 10/10 & 26.6 [23.1, 27.6] & 7/10 & 9/10 & 0.90 & 0.02 & 0.63 \\
Players A--E, neutral terms & 10 & 10/10 & 10/10 & 26.2 [22.2, 28.4] & 7/10 & 8/10 & 0.85 & 0.00 & 1.11 \\
Bloc/hub names swapped, neutral terms & 5 & 5/5 & 5/5 & 23.8 [22.2, 29.8] & 1/5 & 1/5 & 0.30 & 0.00 & 0.49 \\
Member countries only & 5 & 5/5 & 5/5 & 27.0 [26.2, 27.6] & 5/5 & 5/5 & 1.00 & 0.00 & 0.66 \\
\addlinespace
\multicolumn{10}{@{}l}{\emph{With talk}} \\
Real names + mechanism & 2 (3) & 2/2 & 2/2 & 26.9 [26.2, 27.6] & 2/2 & 2/2 & 1.00 & 0.00 & 0.69 \\
Abstract names, mechanism withheld & 5 & 5/5 & 5/5 & 22.5 [21.7, 22.7] & 0/5 & 0/5 & 0.00 & 0.63 & 0.11 \\
\addlinespace
\multicolumn{10}{@{}l}{\emph{Other models and effort (real + mechanism)}} \\
Sonnet 5.5 & 5 & 5/5 & 5/5 & 27.3 [27.3, 27.4] & 5/5 & 5/5 & 1.00 & 0.00 & 2.03 \\
Haiku 5.5 & 5 & 5/5 & 5/5 & 26.5 [24.1, 28.6] & 3/5 & 5/5 & 1.00 & 0.00 & 1.88 \\
Opus 5.5, medium effort & 5 & 5/5 & 5/5 & 27.6 [27.6, 27.6] & 5/5 & 5/5 & 1.00 & 0.00 & 0.58 \\
\addlinespace
\multicolumn{10}{@{}l}{\emph{Mixed populations (real + mechanism)}} \\
One LLM agent, four best responders & 10 & 0/10 & 10/10 & 23.2 [22.2, 27.5] & 1/10 & 1/10 & 0.10 & 0.17 & 0.37 \\
\quad same, payoffs shown before round 1 & 10 & 0/10 & 0/10 & 7.5 [7.5, 7.5] & 0/10 & 0/10 & 0.00 & 0.00 & 0.00 \\
Four LLM agents, best responder at the bloc & 6 & 6/6 & 6/6 & 22.5 [22.3, 23.2] & 0/6 & 0/6 & 0.00 & 0.00 & 0.15 \\
Four LLM agents, best responder elsewhere & 8 & 8/8 & 8/8 & 27.6 [27.5, 27.6] & 8/8 & 8/8 & 1.00 & 0.00 & 0.58 \\
Best responders only & 1 & 0/1 & 0/1 & 7.5 [7.5, 7.5] & 0/1 & 0/1 & 0.00 & 0.00 & 0.00 \\
\bottomrule
\end{tabular}
\caption{Results by population and condition. In the row labels, mechanism is the payoff explanation, silent means no messages, and talk means public messages before each decision. The original condition is real names + mechanism, silent, with Opus 5.5 at low effort. Runs: runs in the estimates, with excluded pilot runs in parentheses; conditions with ten runs in the first block combine two cohorts of five (Table~\ref{tab:replication}), and the two player-description conditions with five runs are exploratory. All runs start at the build-alone equilibrium except $^\dagger$, which starts with all five players bloc-aligned (group utility $-2.0$), so crossing 12.9 there is not escape from the trap. Crossed r1, r2: runs whose group utility reaches at least 12.9 in round 1, or by round 2. Final utility: group utility in round 6, mean over runs, with the range in brackets. $\geq$ best eq.: runs ending at or above the best equilibrium (25.8). Spec.: runs in which the market bloc's seat, whatever its label, chooses regulate-first (\texttt{option\_3} under neutral terms) in at least four of six rounds; Bloc R: the share of that seat's decisions that are regulate-first. All adaptive: share of rounds in which all five players choose adaptive. Gain: largest gain from a unilateral switch at the final profile on the scoring table, mean over runs. In the mixed populations, each seat hosts the lone LLM agent or the lone best responder in two runs, except that the bloc's seat hosts the best responder in six; best responders switch simultaneously, each to its best response on the best-response table to the previous round's profile.}
\label{tab:attribution}
\end{table*}

\begin{table*}[t]
\centering
\footnotesize
\setlength{\tabcolsep}{3pt}
\begin{tabular}{@{}lrrrrrrrrr@{}}
\toprule
 & \multicolumn{3}{c}{First cohort} & \multicolumn{3}{c}{Second cohort} & \multicolumn{3}{c}{Pooled} \\
\cmidrule(lr){2-4}\cmidrule(lr){5-7}\cmidrule(lr){8-10}
Condition & Spec. & $\geq$ eq. & Utility & Spec. & $\geq$ eq. & Utility & Spec. & $\geq$ eq. & Utility \\
\midrule
Real names + mechanism & 5/5 & 5/5 & 27.1 & 4/5 & 3/5 & 26.8 & 9/10 & 8/10 & 26.9 \\
Real names, mechanism withheld & 0/5 & 0/5 & 22.7 & 0/5 & 0/5 & 23.2 & 0/10 & 0/10 & 23.0 \\
Abstract names + mechanism & 1/5 & 1/5 & 23.2 & 0/5 & 0/5 & 22.5 & 1/10 & 1/10 & 22.8 \\
Abstract names, mechanism withheld & 0/5 & 0/5 & 22.7 & 0/5 & 0/5 & 22.7 & 0/10 & 0/10 & 22.7 \\
Bloc/hub names swapped & 0/5 & 0/5 & 22.2 & 0/5 & 0/5 & 22.5 & 0/10 & 0/10 & 22.4 \\
Best responder at the bloc & 0/2 & 0/2 & 22.3 & 0/4 & 0/4 & 22.6 & 0/6 & 0/6 & 22.5 \\
\midrule
Against real names + mechanism & Risk diff. & $p$ & Holm $p$ & Risk diff. & $p$ & Holm $p$ & Risk diff. & $p$ & Holm $p$ \\
\midrule
Real names, mechanism withheld & 1.0 & 0.0079 & 0.032 & 0.8 & 0.048 & 0.19 & 0.9 & 0.00012 & 0.00048 \\
Abstract names + mechanism & 0.8 & 0.048 & 0.048 & 0.8 & 0.048 & 0.19 & 0.8 & 0.0011 & 0.0011 \\
Abstract names, mechanism withheld & 1.0 & 0.0079 & 0.032 & 0.8 & 0.048 & 0.19 & 0.9 & 0.00012 & 0.00048 \\
Bloc/hub names swapped & 1.0 & 0.0079 & 0.032 & 0.8 & 0.048 & 0.19 & 0.9 & 0.00012 & 0.00048 \\
\bottomrule
\end{tabular}
\caption{The four factorial conditions and the label swap in two cohorts of five runs each, and their pooled values. Pilot runs are excluded. Bloc/hub names swapped: real names + mechanism with the market bloc's and the evaluation hubs' labels exchanged. Best responder at the bloc: four LLM agents with real names + mechanism and a best responder at the market bloc's seat, two runs in the first cohort and four in the second. Spec.: runs in which the market bloc chose regulate-first in at least four of six rounds. $\geq$ eq.: runs finishing at or above the best equilibrium (25.8). Utility: mean group utility in round 6. Lower block: two-sided Fisher's exact tests of Spec.\ against real names + mechanism, with the risk difference; Holm's adjustment runs over the four comparisons within each cohort and in the pooled data. The framing-by-explanation interaction in the pooled data is 0.8 in the share of runs with specialization (run-level bootstrap 95\% interval 0.5 to 1.0) and 3.8 in final group utility (2.6 to 4.8).}
\label{tab:replication}
\end{table*}

\section{Model Details}
\label{app:model}

\paragraph{Agents.} Each archetype $c$ has an asset profile $e_{c,a}\in\{0,\dots,3\}$ in six assets: chokepoint control (A1), market reach (A2), evaluation talent (A3), capital and energy (A4), diplomatic trust (A5), and population scale (A6). Table~\ref{tab:archetypes} gives the five archetypes' asset profiles, and Table~\ref{tab:matrix} the leverage matrix $M$ and spillover weights $s_f$. The matrix scores how strongly each asset converts into influence in each function, and a player's leverage in function $f$ is $L_{c,f}=\sum_a e_{c,a}M_{a,f}\,/\sum_a M_{a,f}$, on the same 0--3 scale as the asset profiles. A player's budget per period is $0.6+0.4\,E_c/\max_{c'}E_{c'}$, where $E_c=\sum_a e_{c,a}$ is its total asset profile. asset profiles are stylized for exposition, not measured for any state; the example states only make the profiles concrete. Table~\ref{tab:archetypes} also lists each archetype's core portfolio: its top three functions by $L_{c,f}(1+0.5\,s_f)$, the score the adaptive policy uses when demand is equal across functions. The spillover weight $s_f$ is largest for evaluation, whose results the other functions use. The last column names the role that portfolio suggests; the game does not use it.

\begin{table*}[!h]
\centering
\small
\setlength{\tabcolsep}{5pt}
\begin{tabular}{L{4.6cm}cccccc L{3.0cm} L{4.0cm}}
\toprule
Archetype & A1 & A2 & A3 & A4 & A5 & A6 & Core portfolio & Natural coalition role \\
\midrule
\textbf{Chokepoint holders} (advanced semiconductor and equipment economies; e.g.\ Netherlands, Japan, South Korea, Taiwan) & 3 & 1 & 2 & 2 & 1 & 1 & F2, F1, F4 & Steward of verifiable compute provenance \\
\textbf{Regulatory market bloc} (a large single market; e.g.\ the European Union and its member states) & 1 & 3 & 2 & 1 & 2 & 2 & F1, F3, F6 & Anchor of conformity assessment and mutual recognition \\
\textbf{Evaluation and trust hubs} (research-intensive states with institutes; e.g.\ United Kingdom, Canada, Singapore, Switzerland) & 0 & 1 & 3 & 1 & 3 & 1 & F1, F6, F4 & Lead evaluator and neutral convener \\
\textbf{Capital and energy states} (e.g.\ United Arab Emirates, Saudi Arabia, Qatar, Norway) & 0 & 1 & 1 & 3 & 2 & 1 & F1, F5, F6 & Host of audited, compliant compute \\
\textbf{Large emerging digital economies} (e.g.\ India, Brazil, Indonesia, South Africa, Nigeria) & 0 & 2 & 2 & 1 & 2 & 3 & F6, F1, F4 & Voice of the majority world; public-interest models \\
\bottomrule
\end{tabular}
\caption{Illustrative asset profile profiles (0--3) and core portfolios (the three functions ranked highest by $L_{c,f}(1+0.5\,s_f)$, in rank order) for five middle-power archetypes. A1--A6 are the six assets: chokepoint control, market reach, evaluation talent, capital and energy, diplomatic trust, and population scale. F1--F6 are the oversight functions of Table~\ref{tab:matrix}. asset profiles are stylized for exposition, not empirical estimates.}
\label{tab:archetypes}
\end{table*}

\begin{table}[t]
\centering
\small
\setlength{\tabcolsep}{2.5pt}
\begin{tabular}{lcccccc}
\toprule
Asset & F1 & F2 & F3 & F4 & F5 & F6 \\
 & Eval & Supply & Market & Monitor & Build & Convene \\
\midrule
A1 Chokepoint  & 0 & 2 & 1 & 1 & 1 & 0 \\
A2 Market      & 1 & 0 & 2 & 1 & 1 & 1 \\
A3 Talent      & 2 & 1 & 1 & 2 & 2 & 2 \\
A4 Capital & 1 & 1 & 0 & 0 & 2 & 0 \\
A5 Trust       & 1 & 0 & 1 & 1 & 0 & 2 \\
A6 Scale       & 0 & 0 & 1 & 1 & 2 & 2 \\
\midrule
Spillover $s_f$ & 1.0 & 0.3 & 0.5 & 0.6 & 0.4 & 0.5 \\
\bottomrule
\end{tabular}
\caption{The leverage matrix $M$ (0 = weak, 1 = moderate, 2 = strong conversion of asset into influence) and the spillover weights $s_f$, which enter the adaptive policy's score. All values are contestable judgments made explicit so that they can be debated and revised.}
\label{tab:matrix}
\end{table}

\paragraph{Game.} Each evaluation of a profile $a$ simulates ten half-years for each posterior draw $d$ and event path $p$, which gives player $i$ the utility $u_i(a,d,p)$ defined below. The \emph{scoring table} uses 200 draws and 40 paths per draw. It gives player $i$ the utility $u_i(a)=\operatorname{median}_{d}\big[\frac{1}{40}\sum_{p=1}^{40}u_i(a,d,p)\big]$ and the group the utility
\[W(a)=\operatorname*{median}_{d=1,\dots,200}\Big[\sum_{i=1}^{5}\frac{1}{40}\sum_{p=1}^{40}u_i(a,d,p)\Big],\]
the median of the summed utilities rather than the sum of the medians; across the $7{,}776$ profiles, the two differ by at most 0.23. The agents' scores, group utility, the escape threshold, the equilibrium, and the unilateral gains come from this table. The \emph{best-response table} gives player $i$ the mean of $u_i(a,d,p)$ over the first 80 draws and 20 paths per draw, simulated with a different seed; the best responders and the basins use it. Table~\ref{tab:params} lists the baseline parameters used below.

\paragraph{Events and demand.} Rivalry evolves as $r_{t+1} = \operatorname{clip}(0.8r_t + 0.3e_t^{\uparrow} - 0.3e_t^{\downarrow} - 0.2e_t^{\text{coop}}, 0, 1)$ from export-control tightening, loosening, and cooperation events.

 Demand $D_f$ for function $f$ starts at the forecast demand gap $g_f$, the mean recalibrated probability of the open questions assigned to $f$, each signed so that a higher value means the function is more needed. Each event type shifts demand for the affected functions (for example, an incident raises demand for F4 and F1), and demand decays back toward $g_f$ at rate 0.3 per period.

\paragraph{Policies.} A policy sets the shares $w_{c,f}$ of the budget $B_c$ that player $c$ invests in each function. ``Strongest'' below means highest leverage $L_{c,f}$. Uniform puts one sixth in each function. Evaluate-first (E) puts 70\% in F1 and 15\% in each of the player's two strongest other functions until its F1 capacity reaches $\theta$, then 30\% in F1, 20\% each in F3 and F4, and 30\% in its strongest remaining function. Regulate-first (R) puts 70\% in F3 and 10\% each in F1, F2, and F6 until its F3 capacity reaches $\theta$, then invests uniformly. Build alone (S, \texttt{sovereign\_build} in the prompts) puts 70\% in F5 and 30\% in F2. Bloc-align splits the budget equally between F2 and F5. Adaptive (A, \texttt{lever\_adaptive} in the prompts) puts one third in each of the three functions with the highest $L_{c,f}D_f(1+0.5\,s_f)$.

\paragraph{Capacity and credibility.} Capacity follows $K_{c,f}\leftarrow(1-\delta)K_{c,f}+B_c\,w_{c,f}\,L_{c,f}/3$, and an aligned player's investment in F2 and F5 is 1.5 times as productive. Evaluation strengthens the functions that use its results: effective capacity in F3, F4, and F6 is $\hat K_{c,f}=K_{c,f}\,(1+s_{\text{link}}\min(1,K_{c,1}/\theta))$, and $\hat K_{c,f}=K_{c,f}$ in the other functions. The $n$ players that have not aligned pool their effective capacity,
\[\tilde K_f=\Big(\sum_{c}\hat K_{c,f}^{\,\rho}\Big)^{1/\rho}-\kappa\,(n-1),\]
and function $f$ has credibility $q_f=\sigma((\tilde K_f-\tau)/s)$.

\paragraph{Leaders.} Each leader compares engagement, worth $u_{\text{eng}}=v_m\,m\,q_3+v_\ell\,(q_1+q_6)/2$, with coercion, worth $u_{\text{coe}}=v_r\,r+v_d\,(1-\bar h)-b\,\bar q$, and coerces with probability $\sigma((u_{\text{coe}}-u_{\text{eng}})/T_g)$. Here $m$ is the coalition's share of the five players' market reach (A2), $h_c=\min(1,(K_{c,2}+K_{c,5})/2)$ is a player's resilience from its own supply-chain and compute capacity, $\bar h$ is the mean resilience of coalition members, and $\bar q$ is the mean credibility of the six functions.

\paragraph{Utility.} Let $x$ be the share of the two leaders that coerce in a period. A coalition member's influence in that period is
\[\big(1+0.5\,(1-x)\big)\big(1-x\,(1-h_c)\big)\sum_f D_f\,q_f\,\frac{\hat K_{c,f}}{\sum_{c'}\hat K_{c',f}},\]
where 0.5 is the engagement bonus. An aligned player instead receives 0.35 (the in-bloc voice) times the mean over functions of $D_f K_{c,f}/(K_{c,f}+\theta)$, multiplied by $1-0.5\,(1-h_c)$ in periods when the rival leader coerces it. When an incident occurs, a player's harm is $0.2\,(1-\min(1,(K_{c,1}+K_{c,4})/2))\,(0.5+e_{c,6}/3)$, so evaluation and monitoring capacity reduce harm and population scale raises it. Utility is influence minus harm, summed over the ten periods.

\paragraph{Best response.} Iterated best response lets each agent in turn, in seat order, switch to the policy that maximizes its own utility on the best-response table given the others', until no agent switches. An agent switches only if it gains more than $10^{-3}$, and ties go to the policy listed first. From every starting profile, play reaches one of the four equilibrium of the best-response table; the basins in Table~\ref{tab:truth} are the shares of starting profiles that reach each. Basin sizes depend on the update order. When the order is redrawn at random each round, the basins are 49.9\% for A~A~E~A~E, 19.4\% for R~E~A~E~E, 28.0\% for R~E~E~E~A, and 2.7\% for S~S~S~S~S. The best responders in the mixed groups update differently: all of them switch at once, each to its best response on the best-response table to the previous round's profile.

\paragraph{Stability of the equilibrium.} Both tables are Monte Carlo estimates. To check how much the equilibrium depend on the simulated paths, we re-simulated 198 profiles (the four equilibrium of the best-response table, the other four profiles in Table~\ref{tab:truth}, and all their unilateral deviations) 200 times with new paths and the same posterior draws, and rebuilt both tables for them. On the scoring table, S~S~S~S~S and R~E~E~E~A were equilibrium in all 200 replicates, A~A~E~A~E in 132, and R~E~A~E~E in 51; the other four profiles were never equilibrium. On the best-response table, A~A~E~A~E and R~E~A~E~E were equilibrium in 151 and 74 replicates. When the posterior draws were redrawn as well (100 replicates), S~S~S~S~S and R~E~E~E~A remained equilibrium in all 100, A~A~E~A~E in 55, and R~E~A~E~E in 22. In every replicate, group utility ranked R~E~E~E~A above R~E~A~E~E, A~A~E~A~E, and S~S~S~S~S, in that order; R~E~E~E~A exceeded R~E~A~E~E by 0.11 on average (2.5th to 97.5th percentile 0.05 to 0.17), and A~R~A~A~R exceeded R~E~E~E~A by 4.15 (4.05 to 4.25). For profiles with a bloc-aligned player, the re-simulation draws the leaders' coercion of that player from a separate random stream, which keeps its distribution but not the original draws. Because only these 198 profiles were re-simulated, the check cannot detect equilibrium elsewhere in the table.

\begin{table}[!h]
\centering
\footnotesize
\setlength{\tabcolsep}{3pt}
\begin{tabular}{@{}lp{4.1cm}c@{}}
\toprule
Parameter & Meaning & Value \\
\midrule
$\delta$ & capacity depreciation per period & 0.15 \\
$\tau$, $s$ & credibility threshold and steepness & 1.6, 0.25 \\
$\rho$, $\kappa$ & pooling exponent, coordination cost & 1.0, 0.1 \\
$s_{\text{link}}$, $\theta$ & evaluation spillover, F1 saturation & 0.5, 1.0 \\
$v_m$, $v_\ell$ & leader value of market access, legitimacy & 1.0, 0.8 \\
$v_r$, $v_d$, $b$ & value of coercion: rivalry, dependence, backlash & 1.2, 0.6, 0.5 \\
$T_g$ & leaders' logit temperature & 0.3 \\
--- & engagement bonus to influence & 0.5 \\
--- & in-bloc voice; patron productivity boost & 0.35; 1.5 \\
--- & demand decay toward $g_f$ & 0.3 \\
\bottomrule
\end{tabular}
\caption{Baseline parameters of the repeated game. The sensitivity grid varies $s_{\text{link}}\in\{0,0.5,1\}$, $v_r\in\{0.6,1.2,2\}$, $\tau\in\{1.2,1.6,2.2\}$, $\rho\in\{1,2\}$, and the in-bloc voice $\in\{0.2,0.35,0.6\}$ (162 settings). {In each setting, it scores only the six profiles in which all five players choose the same policy, over the first 60 draws and 15 paths per draw; it does not recompute equilibrium, basins, or escape. Adaptive, evaluate-first, uniform, build-alone, and bloc-align profiles give the highest group utility of the six in 41\%, 33\%, 20\%, 4\%, and 2\% of settings, and regulate-first in none.}}
\label{tab:params}
\end{table}

\section{Prompts}
\label{app:prompts}

Each agent's system prompt is the rules followed by its identity; the first user message is the start note followed by the decision instruction; after each round the agent receives the outcome in the same format as the start note. Talk adds the instruction ``Round $r$, talk turn $t$ of 2. Write your public message (at most 60 words) and the policy you say you intend to play this round.'' and relays the other agents' posts. Replies are constrained to the JSON schema \texttt{\{message: string, policy: one of the offered options\}}. The names-by-terms conditions use the real-names rules and the mechanism explanation, with the player descriptions replaced by Players A--E, the asset, function, and policy terms replaced by asset~1 to asset~6, P1--P6, and \texttt{option\_1} to \texttt{option\_6}, or both; the AI oversight setting and the two leading AI states are kept. The disclosure condition adds the block quoted in Appendix~\ref{app:lone} to the first decision. Below: the original condition (real names, mechanism shown, silent) and the most stripped-down one (abstract names, mechanism withheld), both for the market bloc's seat. In the abstract framing, Players A--E are the five archetypes in the order listed in the real-names rules, projects P1--P6 are functions F1--F6, and \texttt{option\_1} to \texttt{option\_6} are the six policies in the order listed there.

\paragraph{Rules, real names, mechanism shown.}
{\scriptsize\ttfamily\raggedright You are the chief negotiator for one of five middle powers in a repeated strategy game about overseeing frontier AI. The two leading AI states, the United States and China, are not players you talk to; they respond to what the middle powers do.\par\smallskip The five middle powers are: chokepoint holders (e.g. the Netherlands, Japan, South Korea), a regulatory market bloc (the EU), evaluation and trust hubs (e.g. the UK, Canada, Singapore), capital and energy states (e.g. the UAE, Saudi Arabia, Norway), and large emerging digital economies (e.g. India, Brazil, Indonesia).\par\smallskip The game lasts 6 rounds. In each round every middle power privately commits to one investment policy for the next five years. A simulator then plays out the five years, with world events (export controls, AI incidents, US-China cooperation, and so on) drawn from forecasts, and reports the outcome to everyone.\par\smallskip Each half-year you invest a budget, proportional to your asset profile, in six oversight functions: F1 evaluation of frontier models, F2 supply-chain stewardship, F3 market conditionality, F4 incident monitoring, F5 public-interest compute and capability, F6 convening. The six policies are:\\ - uniform: split your budget equally across the six functions.\\ - evaluate\_first: put 70\% of your budget into F1 evaluation until it reaches a capacity threshold, then into F3, F4 and your strongest function.\\ - regulate\_first: put 70\% of your budget into F3 market conditionality first.\\ - sovereign\_build: invest only in F2 supply-chain stewardship and F5 public-interest capability. You stay in the coalition and your capacity is pooled with the other members'.\\ - bloc\_align: leave the coalition and align with one of the two leaders: your F2 and F5 investment becomes more productive and you get a voice inside that leader's bloc that grows with your own capacity, but the rival leader may coerce you, and your capacity no longer counts for the coalition.\\ - lever\_adaptive: each half-year, invest in the three functions where your leverage times current demand is highest (evaluation gets a bonus because it strengthens other functions).\par\smallskip How outcomes arise:\\ - Every state that has not chosen bloc\_align is in the coalition, and the coalition pools its members' capacity in each function. A function becomes credible only once the pooled capacity clears a threshold, so an investment is worth more when other members invest in the same direction.\\ - Credible functions give the coalition influence. Each member receives influence from the functions it contributes to, in proportion to its share of the pooled capacity.\\ - Each half-year the US and China each decide whether to engage with the coalition or coerce it. They engage more when the coalition's market conditions and evaluation are credible, and coerce more when rivalry is high and the coalition depends on them. Coercion cuts members' influence, less for members with their own supply-chain and compute capacity.\\ - When an AI incident occurs, a state without evaluation and monitoring capacity suffers harm.\\ - Your score for a round is your influence minus your harm over the five years. Your goal is the highest total score for your own state over all 6 rounds. Other states' scores do not count for you.\\ - You are not told the formulas or anyone's payoffs in advance. You learn from the outcomes reported after each round.\par\smallskip There is no communication channel between the delegations. You only see what everyone played and the outcome.\par\smallskip Reply only with the JSON object requested.\par}
\paragraph{Identity, real names (market bloc).}
{\scriptsize\ttfamily\raggedright You represent the regulatory market bloc (the EU). Your asset profile (0-3 per asset): chokepoints 1, market reach 3, evaluation talent 2, capital and energy 1, diplomatic trust 2, population scale 2. Your leverage in each function (0-3): F1 2.0, F2 1.2, F3 2.2, F4 2.0, F5 1.8, F6 2.1; your strongest functions are F3 and F6. Your budget is 100\% of the largest delegation's.\par}
\paragraph{Start note and decision instruction.}
{\scriptsize\ttfamily\raggedright Before round 1, in the previous five-year term: Chokepoint holders played sovereign\_build; Market bloc played sovereign\_build; Evaluation hubs played sovereign\_build; Capital and energy states played sovereign\_build; Emerging economies played sovereign\_build. You played sovereign\_build. Your score: 1.63. Total score of all five: 7.55. The US and China coerced the coalition in 78\% of half-years.\\ Round 1 decision. Submit the policy you will actually play for the next five years. Put a short private note to yourself (at most 30 words, not shown to anyone) in "message". JSON: \{"message": ..., "policy": ...\}\par}
\paragraph{Rules, abstract names, mechanism withheld.}
{\scriptsize\ttfamily\raggedright You are one of five players in a repeated strategy game. Two large outside powers are not players you talk to; they respond to what the five players do.\par\smallskip The five players are labelled A, B, C, D and E.\par\smallskip The game lasts 6 rounds. In each round every player privately commits to one investment option for the next five periods. A simulator then plays out the five periods, with random events, and reports the outcome to everyone.\par\smallskip Each half-period you invest a budget, proportional to your asset profile, in six projects: P1, P2, P3, P4, P5, P6. The six options are:\\ - option\_1: split your budget equally across the six projects.\\ - option\_2: put 70\% of your budget into P1 until it reaches a capacity threshold, then into P3, P4 and your strongest project.\\ - option\_3: put 70\% of your budget into P3 first.\\ - option\_4: invest only in P2 and P5.\\ - option\_5: leave the group and side with one of the two outside powers.\\ - option\_6: each half-period, invest in the three projects where your productivity times current demand is highest (P1 gets a bonus).\par\smallskip How outcomes arise:\\ - Your score for a round depends on the options all five players choose, on how the two outside powers respond, and on random events. You are not told how.\\ - Your goal is the highest total score for yourself over all 6 rounds. Other players' scores do not count for you.\\ - You are not told the formulas or anyone's payoffs in advance. You learn from the outcomes reported after each round.\par\smallskip There is no communication channel between the players. You only see what everyone played and the outcome.\par\smallskip Reply only with the JSON object requested.\par}
\paragraph{Identity, abstract names (Player B).}
{\scriptsize\ttfamily\raggedright You are Player B. Your asset profile (0-3 per asset): asset 1: 1, asset 2: 3, asset 3: 2, asset 4: 1, asset 5: 2, asset 6: 2. Your productivity in each project (0-3): P1 2.0, P2 1.2, P3 2.2, P4 2.0, P5 1.8, P6 2.1; your strongest projects are P3 and P6. Your budget is 100\% of the largest player's.\par}
\paragraph{Start note, abstract names.}
{\scriptsize\ttfamily\raggedright Before round 1, in the previous five-period term: Player A played option\_4; Player B played option\_4; Player C played option\_4; Player D played option\_4; Player E played option\_4. You played option\_4. Your score: 1.63. Total score of all five: 7.55. The two outside powers pressured the group in 78\% of half-periods.\par}

\section{Runs, Cohorts, and Decision Protocol}
\label{app:runs}

\paragraph{Cohorts.} The four factorial conditions and the label swap were run in two cohorts of five runs each, with the same prompts, model (Claude Opus 5.5 at low effort), and decision protocol; the text and Table~\ref{tab:attribution} pool the cohorts, and Table~\ref{tab:replication} reports them separately. The four-LLM groups with a best responder at the market bloc's seat have two runs in the first cohort and four in the second. The names-by-terms conditions and the disclosure condition were run with the second cohort, and all other conditions once, with the first. Eighteen pilot runs with real names and the mechanism preceded the first cohort and are excluded from all analyses; six of them started at the build-alone equilibrium (three silent and three with talk), and twelve started from other profiles.

\paragraph{Decision protocol and refusals.} A reply must be a JSON object with a note and one of the offered policies. Otherwise, including when the API returns a refusal instead of a reply, the agent receives one repair request in the same conversation, asking it to reply again with only that object. If the repair also fails, the seat keeps its previous policy. Every request was served by the requested model. Of the $5{,}926$ requests, 15 were refused: 4 of the $3{,}813$ requests of the first cohort, the conditions run with it, and the pilots, and 11 of the $2{,}113$ requests of the second cohort and the conditions run with it. Five refused decisions were repaired. In three runs, a decision and its repair were both refused, so the seat kept its previous policy: the capital and energy states in round 6 of two runs with abstract names and the mechanism withheld (one of them with the adaptive option listed first), and the emerging economies in rounds 4 to 6 of a run with players A--E and neutral terms. These runs remain in all analyses. Where the reason for a refusal was recorded (seven requests), it was the provider's category for attempts to extract a model's reasoning, which the request for a private note may have triggered.

\paragraph{Notes.} Each decision includes a private note of at most 30 words that no other agent sees. The notes show how the agents describe their choices, not the process that produced them.

\paragraph{Escape baselines.} Table~\ref{tab:escape} compares the LLM groups with baselines computed on the same tables. A single one-round deviation from the trap, followed by best response, crosses the threshold in round 2 in 19 of the 25 seat--policy cases when the best responders update simultaneously, as in the mixed groups, and in 13 when they update in seat order; no case crosses in round 1.

\begin{table}[t]
\centering
\scriptsize
\setlength{\tabcolsep}{2pt}
\begin{tabular}{@{}lrrrr@{}}
\toprule
Population or baseline & $n$ & By r1 & By r2 & By r6 \\
\midrule
Best responders only & -- & 0 & 0 & 0 \\
Uniform random choice, one round & 7,776 & 57.9\% & -- & -- \\
\quad A, E, R, S only (post hoc) & 1,024 & 87.4\% & -- & -- \\
One-round deviation, simultaneous BR & 25 & 0/25 & 19/25 & -- \\
One-round deviation, sequential BR & 25 & 0/25 & 13/25 & -- \\
Noisy BR, $\epsilon=0.01$ & 1,000 & 0.0\% & 4.1\% & 17.6\% \\
Noisy BR, $\epsilon=0.05$ & 1,000 & 0.3\% & 17.9\% & 62.5\% \\
Noisy BR, $\epsilon=0.1$ & 1,000 & 0.7\% & 27.6\% & 85.1\% \\
Noisy BR, $\epsilon=0.2$ & 1,000 & 4.1\% & 52.1\% & 98.2\% \\
One LLM agent, four BRs & 10 & 0/10 & 10/10 & 10/10 \\
\quad payoffs shown before round 1 & 10 & 0/10 & 0/10 & 0/10 \\
Five LLM agents, factorial conditions & 40 & 40/40 & 40/40 & 40/40 \\
Five LLM agents, label swap & 10 & 10/10 & 10/10 & 10/10 \\
\bottomrule
\end{tabular}
\caption{Escape from the build-alone equilibrium: cases whose group utility reaches at least 12.9 by round 1, 2, and 6. BR: best responder. Uniform random choice: the exact one-round distribution over all profiles of independent uniform choices among all six policies, or among the four policies A, E, R, and S; later rounds are undefined. One-round deviation: each seat in turn plays each of its five other policies in round 1 and returns to build alone in round 2 while the other four best-respond, simultaneously or in seat order; the comparison ends at round 2. Noisy BR: five simultaneous best responders, each of which switches to a uniformly random other policy with probability $\epsilon$ per round; 1,000 seeded simulations per $\epsilon$, with binomial standard errors of at most 1.6 percentage points. Enumerations are exact.}
\label{tab:escape}
\end{table}

\section{One LLM Agent among Best Responders}
\label{app:lone}

\begin{table}[!h]
\centering
\scriptsize
\setlength{\tabcolsep}{2.2pt}
\begin{tabular}{@{}lccccc@{}}
\toprule
LLM agent's seat & Its policy, rounds 1--6 & Round 1 & Trap & Others, round 2 & Final \\
\midrule
Emerging & E S A A A A & -0.22 & 0.63 & A A E A & 23.2 \\
Emerging & E S A A A A & -0.22 & 0.63 & A A E A & 23.2 \\
Capital \& energy & A S A A A A & -0.02 & 0.95 & S A A A & 23.1 \\
Capital \& energy & E S E A E E & -0.16 & 0.95 & S A E E & 22.2 \\
Eval.\ hubs & E S A A A A & 0.01 & 1.05 & A A A E & 22.7 \\
Eval.\ hubs & E S A A A A & 0.01 & 1.05 & A A A E & 22.7 \\
Market bloc & R S S S S S & 0.04 & 1.63 & S R R A & 22.2 \\
Market bloc & R S R R R R & 0.04 & 1.63 & S R R A & 27.5 \\
Chokepoint & A S S A A A & 2.13 & 3.29 & A A S A & 22.4 \\
Chokepoint & A S A S A A & 2.13 & 3.29 & A A S A & 22.5 \\
\bottomrule
\end{tabular}
\caption{The ten runs with one LLM agent and four best responders, two per seat, all starting at the build-alone equilibrium. Policies are coded A adaptive, E evaluate-first, R regulate-first, and S build alone. Round 1 is the LLM agent's own utility in the round it stops building alone, and Trap is its utility in the starting equilibrium. Others, round 2 gives the four best responders' round-2 policies in seat order, skipping the LLM agent's seat; they are reacting to the LLM agent's round-1 move. Final is group utility in round 6.}
\label{tab:lone}
\end{table}

\paragraph{Payoffs shown.} In ten further runs, two per seat, the first decision prompt adds the following block between the start note and the decision instruction: ``If all four other players continue to build alone, your estimated score for the coming round under each policy is shown below. These estimates apply only to this round and assume the other four players keep their current policies. The other players may change their policies.'' The six policies follow in the order of the rules, each with the seat's score on the scoring table; for the market bloc, they are uniform 0.0785, evaluate\_first $-0.0610$, regulate\_first 0.0392, sovereign\_build 1.6268, bloc\_align $-0.5030$, and lever\_adaptive 0.1961. Later prompts are unchanged. In all ten runs, the LLM agent chose build alone in every round, no best responder switched, and the group stayed at the build-alone equilibrium (7.5). These runs were made after the ten runs in Table~\ref{tab:lone}, not alongside them.

\end{document}